\documentclass[12pt, article]{amsart}

\begin{document}

\title{Applications of Number Theory in Cryptography}

\author{Navita Mishra}
\author{Razvan Teodorescu}

\begin{abstract}
We explore an application of the statistics of the nontrivial Riemann zeta zeros to cryptography. These zeros are closely tied to the distribution of the primes, and their normalized nearest-neighbor spacings appear to follow the eigenvalue statistics of the Gaussian Unitary Ensemble (GUE), a conjectured connection known as the Montgomery--Odlyzko law that is supported by extensive numerical evidence. We give a self-contained introduction to the relevant random matrix theory, including a maximum-entropy derivation of the Gaussian distribution and an explicit computation of the GUE eigenvalue distribution in the $2\times 2$ case. We then propose an encryption scheme in which the secret key is the index $n$ of a zeta zero $a_N(n)$ and the challenge is to count the zeros in the interval $[\alpha\, a_N(n), \beta\, a_N(n)]$ for public $1<\alpha<\beta<2$. With the key, the answer requires a search of order $O(n)$; without it, we argue that an attacker succeeds with probability of order $N^{-1}$, where $N$ is the number of publicly tabulated zeros.
\end{abstract}

\maketitle

\section{Introduction}

Encryption is a powerful tool that helps people ensure privacy and security. This new technology uses a key to scramble data so that it cannot be deciphered by unauthorized parties. However, if someone knows the key, it becomes very simple to decipher the message. These are the components that make up a good encryption scheme. For example, RSA (Rivest-Shamir-Adleman, \cite{RSA}) is an asymmetric encryption algorithm that uses modular arithmetic and Euler's Totient function to generate a private and a public key. As technology has advanced, computer processing speeds have increased and become more developed. Hackers have been able to break more and more encryption, resulting in breaches of privacy.  This calls for using new encryption methods and patterns that are harder for even computers to identify. 

\section{The Riemann Hypothesis}

In number theory, there is a fascinating problem called the Riemann hypothesis, which centers on Riemann zeros. These zeroes originate from the Riemann Zeta function, an analytic continuation of convergent powers series over the set of natural numbers,  defined as 

\[
\zeta(s) = \sum_{n=1}^{\infty} \frac{1}{n^s}, \quad s \in \mathbb{C}.
\]

The zeros  of  this function are conjectured to all be found on the critical line, $z -\frac{1}{2} \in i \mathbb{R}$. Numerical determinations of these zeros show that they follow a mysterious pattern, and that their distribution is deeply linked to that of prime numbers. Therefore, even though we do not know the exact pattern for the distributions of either Riemann zeros or prime numbers, somehow they both end up following a similar distribution. Therefore, designing an encryption procedure which relies on the known features of these distributions (established numerically by very time-consuming algorithms) would be automatically very efficient, since in order to uncover the pattern, a hacker would essentially have to solve the famous open problems giving either the prime distribution or that of the Riemann zeros.  

\section{Random Matrix Theory}

\subsection{Linear algebra}

Random matrix theory happens to provide yet another mysterious relationship to the distribution of Riemann zeros and therefore to that of primes. Square matrices of a given dimension are ``generalized numbers", in that they can be added and multiplied, leading back to another square matrix of the same dimension. However, unlike numbers, there are non-zero matrices which do not have an inverse, and in general their multiplication is not commutative, making their algebra more complicated. When required to have  certain properties, the selected matrices form algebraic structures that allow for more generalizations, as we will see in the subsequent sections. 

We will use the following notations for specific sets of matrices we consider: $GL(n, \mathbb{C})$ is the (non-commutative) group of invertible matrices acting on vectors from $\mathbb{C}^n$. Within this group, we can consider the group of unitary matrices, $U(n)$, defined by the property that they preserve the norm of $\mathbb{C}^n$ vectors, given by 

$$
||v|| = \sqrt{(v, v)}, \quad u, v \in \mathbb{C}^n,
$$ 

\noindent where the scalar product (``dot product") for complex vectors $u, v \in \mathbb{C}^n$ is defined as 

$$
(u, v) = \sum_{j=1}^n \bar u_j v_j = u^{\dag} v, 
$$

\noindent where $\{ u_j \}, \{ v_j \}$ are the components of the vectors $u, v$ and we are using the notation $A^{\dag} = \overline{A}^t$ for the transposition of the complex conjugate of matrix $A$ (which can be a vector), called dual matrix. Then if the norm of the vector $v$ equals the norm of $U v$, this implies

$$
(Uv, Uv) = (v, v) \Rightarrow v^{\dag} U^{\dag} U v = v^{\dag} v \Rightarrow U^{\dag} = U^{-1}, 
$$ 

\noindent which is the defining property of matrices from the unitary group $U(n)$. 

One other group of matrices it is natural to consider consists of self-dual matrices, for which $H^{\dag} = H$. Consider the special numbers $\lambda$ and associated vectors, $v_{\lambda}$, for which the action of the matrix is equivalent to simply scaling by $\lambda$: 

$$
H v_{\lambda} = \lambda v_{\lambda} \Rightarrow (v_{\lambda}, H v_{\lambda}) = \lambda ||v_{\lambda}||^2 
\Rightarrow \lambda = \frac{ (v_{\lambda}, H v_{\lambda}) }{ ||v_{\lambda}||^2}
$$

\noindent Then taking the dual of this formula leads to 

$$
\bar \lambda =  \frac{ (v_{\lambda}, H^{\dag} v_{\lambda}) }{ ||v_{\lambda}||^2} = \frac{ (v_{\lambda}, H v_{\lambda}) }{ ||v_{\lambda}||^2} = \lambda \Rightarrow \lambda \in \mathbb{R}.
$$

\bigskip

\noindent Therefore, self-dual matrices (which do not form a group under multiplication, but instead form an $n-$dimensional vector space over real coefficients) can only have real eigenvalues, or more generally their eigenvalues are restricted to a line in the complex plane, just like the observed zeros of the Riemann zeta function. 

Finally, let us consider the question of self-adjoint matrices which are equivalent in the sense that they share the same eigenvalues. For example, the two matrices 

$$
K = 
\left (
\begin{array}{cc}
\lambda_1 & 0 \\
0 & \lambda_2
\end{array}
\right ), 
\quad 
L = 
\left (
\begin{array}{cc}
\lambda_2 & 0 \\
0 & \lambda_1
\end{array}
\right ) 
$$

\noindent should be considered equivalent as they contain the same information. It therefore becomes necessary to identify all possible forms in which this information may be presented, or in other words, if the self-adjoint matrix $A$ satisfies 

$$
A v = \lambda v, 
$$

\noindent for which matrices $\widetilde{A}, M$ will 

$$
\widetilde{A} M v = \lambda M v
$$

\noindent hold, for all the eigenvalues and eigenvectors $\lambda, v$? Writing $\widetilde{A}$ as $\widetilde{A} = M A Q$, we see that this implies 

$$
M A Q M  v = M A v \Rightarrow Q = M^{-1}
$$

\noindent However, as $\widetilde{A}$ is also self-adjoint, we arrive at the result

$$
\widetilde{A}^{\dag} = \widetilde{A} \Rightarrow (MAM^{-1})^{\dag} = MAM^{-1} \Rightarrow M^{\dag} = M^{-1} \Rightarrow M \in U(n). 
$$

Therefore, for each self-adjoint matrix $A$, we need to ``factor out" the set of matrices of the form $UAU^{\dag}$, where $U \in U(n)$, as they represent the same eigenvalue information as $A$ itself. This will be most relevant when we define a probability distribution on these sets of matrices, as we will see in the next section. As an example, let us notice that the matrices $K, L$ considered above are indeed related by the formula

$$
L = UKU^{\dag}, \quad 
U = 
\left (
\begin{array}{cc}
 0 & 1 \\
-1 & 0
\end{array}
\right ), 
\quad U \in U(2). 
$$

\subsection{Gaussian distribution}

\subsubsection{The univariate case} 
The univariate Gaussian distribution describes continuously distributed random variables, and emerges as the limit distribution of sample averages in the Central Limit Theorem. To define the univariate Gaussian, let $\mu \in \mathbb{R}, \sigma^2 \in (0, \infty)$ be two real parameters. The Gaussian (or Normal) distribution with mean $\mu$ and variance $\sigma^2$ is defined as 
$$
X \sim N(\mu, \sigma^2) \Rightarrow f_X(x) = \frac{1}{\sqrt{2 \pi \sigma^2}} e^{-\frac{(x-\mu)^2}{2\sigma^2}}, \,\, x \in \mathbb{R}.
$$


In the following derivation, we will demonstrate an essential property that defines the Gaussian distribution, namely the fact that, at fixed mean and variance, the Gaussian is the one distribution which maximizes the ``disorder" represented by the random variable, or more precisely it maximizes the functional called {\it{entropy}}. 

Let $\mathcal{J}$ be the set of all functions $f: \mathbb{R} \to [0, \infty)$ for which the following (improper) integrals exist:
$$
\int_{-\infty}^{\infty} f(x) dx = 1, \quad
\int_{-\infty}^{\infty} xf(x) dx = \mu, \quad 
\int_{-\infty}^{\infty} x^2 f(x) dx = \mu^2 + \sigma^2, 
$$
\noindent where $\mu, \sigma \in \mathbb{R}$ are given real numbers, representing the mean and the variance of the distribution, respectively. We seek the function  $m \in \mathcal{J}$ for which the following integral (the entropy of that distribution) exists and takes the largest possible value:
$$
W[f] = - \int_{-\infty}^{\infty} \ln[f(x)] f(x) dx. 
$$

\bigskip

\noindent To begin,  we let  $\epsilon > 0$ and denote by $S_{\epsilon} \subset \mathbb{R}$ the set on which $f(x) < \epsilon$. Then we have for any $\epsilon_1 > \epsilon_2 > 0$, 

$$
S_{\epsilon_2} \subseteq S_{\epsilon_1} \Rightarrow  S_0 \equiv \lim_{\epsilon_1 \to 0} S_{\epsilon_1} \subseteq S_{\epsilon}, \, \forall \epsilon > 0.
$$

\bigskip 

Since the function $g: (0, \infty) \to \mathbb{R}, \, g(x) = - x \ln x$ is increasing for sufficiently small values of $x$, from

$$
g'(x) = - \ln x - 1 = \ln\left (\frac{1}{x e} \right) > 0, \,\, \forall x < \frac{1}{e}, 
$$

\bigskip

\noindent  we conclude that if $\epsilon \to 0$,

$$
0 \le - \int_{S_{\epsilon}}  f(x) \ln f(x) \, dx < \left ( \epsilon \ln \frac{1}{\epsilon} \right ) |S_{\epsilon}| \to 0, \,\, {\rm{for}} \,\, \epsilon \to 0.
$$


\noindent Also, from the definition of improper integrals, we find that 

$$
\lim_{L \to \infty} \int_{-L}^L x^2 f(x) dx < \infty \Rightarrow \lim_{|x| \to \infty} x^2 f(x) = 0,
$$

\noindent assuming that $S_0 = F_0 \cup (-\infty, a) \cup (b, \infty)$, where $|F_0| < \infty$, we conclude that 

$$
- \int_{S_0}  f(x) \ln f(x) \, dx = 0.
$$

As also 

$$
\int_{S_0} f(x) dx = 0, \quad
\int_{S_0} xf(x) dx = 0, \quad 
\int_{S_0} x^2 f(x) dx = 0, 
$$


\noindent we arrive at the conclusion that the problem may be reduced to the domains of definition on which the functions are strictly positive, that is for 

$$
\widehat{f} : \mathbb{R}\setminus S_0 \to (0, \infty), \quad \widehat{\mathcal{J}} = \{ f \in \mathcal{J} | f(x) > 0  \}.
$$

\bigskip

Let $h: \mathbb{R} \to (0, \infty)$ be a perturbation applied to the solution $m$, then the constrained optimization problem is implemented via Lagrange multipliers $\lambda_{1, 2, 3}$ so that 

$$
-\int_{-\infty}^{\infty} \left [(\widehat{f} + h) \ln (\widehat{f} + h) - \widehat{f} \ln (\widehat{f}) \right ] dx + 
\int_{-\infty}^{\infty} h(x) \left [ \lambda_1 + \lambda_2 x + \lambda_3 x^2 \right ] dx \le 0
$$

\bigskip

Since $\widehat{f} \ne 0$, we can expand 

$$
\ln (\widehat{f} + h) - \ln (\widehat{f}) = \ln \left ( 1 + \frac{h}{\widehat{f}} \right ) = \frac{h}{\widehat{f}} - \frac{1}{2}\left ( \frac{h}{\widehat{f}}\right )^2+ \ldots
$$

\bigskip

\noindent where we have used the fact that $|h|$ is arbitrarily small and the previous analysis showed that we can take $S_{\epsilon}, \epsilon \to 0$ in estimating all these integrals (this makes it possible to ensure that $0 < h < \widehat{f}$ throughout). Keeping only linear and quadratic terms in $h(x)$, we arrive at the condition 

$$
-\int_{-\infty}^{\infty} h(x) \left [\ln \widehat{f} +   \lambda_1 -1 +  \lambda_2 x + \lambda_3 x^2  \right ] dx  - 
\frac{1}{2} \int_{-\infty}^{\infty} \frac{h^2(x)}{\widehat{f}(x)} dx \le 0.
$$

\bigskip

Since $h(x)$ has arbitrary sign and $|h(x)|$ is arbitrarily small, this condition implies that the first integral must vanish identically, therefore

$$
\ln \widehat{f} =  \lambda_1 -1 +  \lambda_2 x + \lambda_3 x^2 \Rightarrow \widehat{f}(x) = 
e^{ \lambda_1 -1 +  \lambda_2 x + \lambda_3 x^2}
$$


This makes it possible to identify $\widehat{f}$ to the density of probability of the Gaussian distribution of mean $\mu$ and variance $\sigma^2$, that is

$$
\widehat{f}(x) = \frac{1}{\sqrt{2 \pi \sigma^2}} \exp{\left [ -\frac{(x-\mu)^2}{2 \sigma^2} \right ]} = f(x) = m(x),
$$

\bigskip

\noindent since this is a strictly positive function everywhere on $\mathbb{R}$. For this function, the functional takes the (maximum) value

$$
W[m] = \ln \sqrt{2 \pi \sigma^2} + \int_{-\infty}^{\infty} m(x) \frac{(x-\mu)^2}{2 \sigma^2} dx = 
\ln \sigma +  \ln \sqrt{2 \pi e}. 
$$

\subsubsection{The multivariate case} To extend the classical univariate Gaussian distribution, 
let   $X, \mu \in \mathbb{R}^n$ and $\Sigma_{n \times n} $ to be a positive-definite quadratic form. The multivariate Gaussian distribution $N(\mu, \Sigma)$ is defined through the probability density function
$$
f(X | \mu, \Sigma) = \frac{1}{\sqrt{(2 \pi)^n \det(\Sigma)}}\exp\left [-\frac{1}{2}(X-\mu)'\Sigma^{-1}(X-\mu) \right ].
$$

\subsubsection{The Gaussian Unitary Ensemble (GUE)} The multivariate Gaussian distribution can obviously be applied to the real vector space formed by self-adjoint matrices of dimension $n$. That is because, as we have seen, every such matrix can be written in the form

$$
A = U D U^{\dag}, \quad U \in U(n),
$$

\noindent with $D$ a real diagonal matrix, therefore equivalent to a real $n$ dimensional vector of the eigenvalues $\{ \lambda_j \}_{j=1}^n$. For this component of the matrix, the corresponding multivariate Gaussian distribution is naturally defined by setting the mean to 0 and  taking the covariance matrix to be the identity, 

$$
\frac{1}{\sqrt{(2 \pi)^n }}\exp\left [-\frac{1}{2}\sum_{j=1}^n |\lambda_j|^2 \right ] = 
\frac{1}{\sqrt{(2 \pi)^n }}\exp\left [-\frac{1}{2}{\rm{Tr }} D^{\dag} D\right ],  
$$

\noindent with ${\rm{Tr }}$ denoting the trace. This is consistent with the equivalence under conjugation by unitary matrices, as 

$$
{\rm{Tr }} A^{\dag} A = {\rm{Tr }} (U D U^{\dag})^{\dag} (U D U^{\dag}) = 
 {\rm{Tr }} (U D^{\dag} U^{\dag}) (U D U^{\dag}) = 
  {\rm{Tr }} (U D^{\dag} D U^{\dag})
$$

\bigskip

Since also ${\rm{Tr }} ABC =  {\rm{Tr }} CAB$ and $U^{\dag}U = \mathbb{I}$, this shows that the probability of density $\exp\left [-\frac{1}{2}{\rm{Tr }} D^{\dag} D\right ]$ is the same for all the matrices sharing the same eigenvalues. 

It remains to define a meaningful probability distribution for the unitary component $U$ of the general decomposition of the self-adjoint matrix as $A = UDU^{\dag}$. In general, this would be a non-trivial question, as extending calculus to a group of matrices is not a straightforward task. Fortunately, the group $U(n)$ can be easily identified to a unit sphere in sufficiently many dimensions: if we regard a unitary matrix $U \in U(n)$ as a set of $n^2$ complex numbers (or $2n^2$ real numbers), then the condition

$$
U^{\dag} U = \mathbb{I}
$$ 

\noindent is equivalent to $n^2$ complex quadratic equations satisfied by these numbers (or $2n^2$ real quadratic equations). As all the entries of the matrix are bounded, this means that their set can be regarded as equivalent to a bounded quadratic surface, or higher-dimensional sphere.  Therefore, the natural probability distribution that can be defined on this set is the uniform distribution which is proportional simply to the measure (such as area or volume in elementary cases) of the set (see \cite{Mehta}).

We conclude by defining the Gaussian Unitary Ensemble (GUE) as the set of self-adjoint matrices, $A = U D U^{\dag}, U \in U(n)$, with probability distribution proportional to the product between the Gaussian weight 

$$
\exp\left [-\frac{1}{2}{\rm{Tr }} A^{\dag} A\right ] = \exp\left [-\frac{1}{2}{\rm{Tr }} D^{\dag} D\right ]
$$

\noindent and the uniform measure on the unitary group $U(n)$. 

\subsubsection{The reduced eigenvalue distribution function} It is instructive to see what happens when we consider computing the reduced (or marginal) distribution on the eigenvalues alone. The case $n=2$ can be solved explicitly: for $U \in U(2)$, we first find that 

$$
U = 
\left (
\begin{array}{cc}
 a & b \\
c & d
\end{array}
\right ) \Rightarrow 
\left (
\begin{array}{cc}
 \bar a & \bar c \\
\bar b & \bar d
\end{array}
\right ) \cdot 
\left (
\begin{array}{cc}
 a & b \\
c & d
\end{array}
\right ) =
\left (
\begin{array}{cc}
 1 & 0 \\
0 & 1
\end{array}
\right ) 
$$

\bigskip

We obtain the (complex) algebraic equations 

$$
\left \{
\begin{array}{ccl}
|a|^2 + |c|^2 & = & 1 \\
\bar a b + \bar c d & = & 0 \\
|b|^2 + |d|^2 & = & 1 
\end{array}
\right . \Rightarrow 
$$

$$
a = e^{i \alpha} \cos \theta, \quad b = e^{i \beta} \sin \theta, \quad c =  - e^{i \gamma} \sin \theta, \quad 
d = e^{i \delta} \cos \theta,
$$

\noindent as long as 

$$
\alpha - \gamma= \beta - \delta := \nu, 
$$

\noindent so that 

$$
A = U D U^{\dag} = \left (
\begin{array}{cc}
 a & b \\
c & d
\end{array}
\right )\cdot 
\left (
\begin{array}{cc}
 \lambda_1 & 0 \\
0 & \lambda_2
\end{array}
\right )\cdot 
\left (
\begin{array}{cc}
 \bar a & \bar c \\
\bar b & \bar d
\end{array}
\right ) = 
$$

\bigskip

$$
\left (
\begin{array}{cc}
 \lambda_1 \cos^2 \theta +  \lambda_2 \sin^2 \theta  & (\lambda_2-\lambda_1)\sin \theta \cos \theta e^{i\nu}  \\
 (\lambda_2-\lambda_1)\sin \theta \cos \theta e^{-i\nu}   &  \lambda_1 \sin^2 \theta +  \lambda_2 \cos^2 \theta  
\end{array}
\right ) 
$$

\bigskip

The product of the differentials of these matrix entries (separately, their real and imaginary parts) becomes 
$$
 \frac{\cos(2\theta) \sin(4\theta)}{4} \, (\lambda_2 - \lambda_1)^2 \, d\theta d \nu d\lambda_1 d\lambda_2
$$

Therefore, when integrating over the ``angular degrees of freedom" $\theta, \nu$, this leads to a reduced distribution function which contains the factor $(\lambda_2 - \lambda_1)^2$, besides an overall numerical normalization constant. This feature generalizes to any number of dimensions, leading to the final result for the eigenvalue distribution function in the GUE:

$$
f(\lambda_1, \lambda_2, \ldots, \lambda_n) \sim 
\prod_{1 \le j < k \le n}|\lambda_j - \lambda_k|^2 \exp\left [-\frac{1}{2}\sum_{j=1}^n |\lambda_j|^2 \right ] 
$$

Having this joint probability distribution for the eigenvalues of a random self-adjoint matrix from the GUE means that, either by computational or numerical methods, it is possible to obtain further statistical information such as the distribution of the largest or smallest eigenvalue, the distribution of the difference between two consecutive eigenvalues, and so forth. 

The observed patterns that were found numerically for these distributions are discussed next, leading to proposed applications to cryptography, both classical and quantum. 

\subsection{The Montgomery-Odlyzko Law and Berry Conjecture}

In explorations carried out analytically (Montgomery \cite{Montgomery}) and numerically by Odlyzko \cite{Odlyzko}, it became increasingly clear that, in the limit $n \to \infty$, the normalized nearest-spacing distributions for both GUE matrix eigenvalues and zeros of the Riemann zeta function, should be identical. This is referred to as either the {\it{GUE Hypothesis}} or the {\it{Montgomery-Odlyzko Law}}. Furthermore, based on this (unproven) hypothesis, Sir Michael Berry (together with John Keating) formulated their own conjecture, according to which the Riemann zeta function can be written as the determinant of an infinite-dimensional matrix $\widehat{H}$, 

$$
\zeta(s) = \det [s\mathbb{I} - \widehat{H}], \quad 
\widehat{H} = \frac{1}{2} \mathbb{I} + i H, 
$$

\noindent with $H$ a self-adjoint matrix corresponding to the energy operator of a chaotic quantum system \cite{Berry}, whose spectrum is therefore properly described by the GUE distribution. 

While neither the Montgomery-Odlyzko Law nor the Berry Conjecture have been proven, the numerical evidence is so abundant and overwhelming that it justifies designing encryption algorithms based on the enormous range of values within which these results have been verified. 

\section{A proposed novel encryption algorithm and its complexity analysis}

The normalized nearest-spacing distribution for the eigenvalues of a GUE matrix is defined in the following way: let $n$ be the matrix dimension (and much larger than 1) and compute first the consecutive differences of eigenvalues, 

$$
d_1 = \lambda_2 - \lambda_1, \ldots, d_k = \lambda_{k+1} - \lambda_k, \ldots d_{n-1} = \lambda_{n} - \lambda_{n-1}
$$

Next, compute the average of the sample $\{d_1, \ldots, d_{n-1} \}$, denoted by $\bar{d}$. Then the normalized nearest-spacing distribution is the empirical distribution of the sample 

$$
\frac{d_1}{\bar d}, \ldots, \frac{d_{n-1}}{\bar d}
$$

Furthermore, in the limit $n\to \infty$, the density function $p(u)$ of this distribution has a known power series expansion in $u$. 

\subsubsection{An encryption algorithm based on the empirical Montgomery-Odlyzko Law}

Let $N \gg 1$ represent the number of nontrivial zeros of the Riemann zeta function with positive imaginary part computed and shared publicly. Stored as an array $a_N$, then $a_N(n), \, 1 \le n \le N,$ would return the value of the $n^{\rm{th}}$ zero at  computational complexity $O(1)$. Then the encryption scheme consists of three pieces of information: the number $n$ (protected key) and two positive rational numbers $\alpha$ and $\beta$, $1 < \alpha < \beta < 2$, which are provided publicly as the challenge. 

The correct answer consists of returning the number of Riemann zeros, $\chi_{n, N}(\alpha, \beta)$ which are found in the interval $[\alpha a_N(n), \beta a_N(n)]$ along the critical line. Therefore, the computational complexity of finding the correct answer when the key is known is of order $O(n)$, since it reduces to a sequential search through the array $a_N$, between (known) values $\alpha a_N(n)$ and $\beta a_N(n)$. In fact, in the limit $N \to \infty$, the Montgomery-Odlyzko Law allows for a more precise estimate for the number of comparisons needed (each at order $O(1)$) can be obtained through the normalized nearest-spacing distribution $p(u)$, as: 

$$
n \int_{\alpha -1}^{\beta -1} p(u) du
$$

On the other hand, the computational complexity required to break the encryption, when the key $n$ is not known, is strictly-speaking infinite, when allowing for arbitrarily large values of $N$. Assuming, however, that the array $a_N$ is known publicly (and therefore this scheme is implemented at a known, albeit very large value for $N$), then the random nature of the distribution of the Riemann zeros renders the probability of guessing the correct value for $\chi_{n, N}(\alpha, \beta)$ to order $N^{-1}$, as it is equivalent to the discrete uniform distribution on $N$ values.  Therefore, the scheme would be extremely safe as already values of $N$ exceeding $10^{20}$ are readily available \cite{Odlyzko}. 

\section{Conclusions}

Major technological advancements call for more secure encryption schemes, which brings to mind various number-theoretic concepts, as discussed in this paper. There is a very unusual correlation between the distribution of prime numbers, the Riemann zeta zeroes, and the eigenvalues of random matrix theory or the matrix Gaussian distribution. By using these special numbers, we can formulate an optimal, secure encryption scheme that would be almost impossible for outsiders to break but very easy to decrypt if they had a small piece of information, which is the ultimate goal.

\end{document}